\PassOptionsToPackage{cmex10}{amsmath}
\documentclass{amsart}
\usepackage{amssymb,amsthm,mathtools,enumitem,booktabs}
\usepackage[hidelinks]{hyperref}
\hypersetup{
  pdftitle={Universal optimality of renormalized jellium energies for completely monotone interactions},
  pdfauthor={David Lee and Alex Rose}
}

\newtheorem{theorem}{Theorem}[section]
\newtheorem{lemma}[theorem]{Lemma}
\newtheorem{proposition}[theorem]{Proposition}
\newtheorem{corollary}[theorem]{Corollary}
\theoremstyle{definition}
\newtheorem{definition}[theorem]{Definition}
\newtheorem{assumption}[theorem]{Hypothesis}
\theoremstyle{remark}
\newtheorem{remark}[theorem]{Remark}
\newtheorem{example}[theorem]{Example}

\newcommand{\R}{\mathbb{R}}
\newcommand{\Z}{\mathbb{Z}}
\newcommand{\N}{\mathbb{N}}
\newcommand{\e}{\mathrm{e}}
\newcommand{\dd}{\,\mathrm{d}}
\newcommand{\one}{\mathbf{1}}
\newcommand{\Ls}{\Lambda}
\newcommand{\eps}{\varepsilon}
\newcommand{\Jel}{\mathcal{J}}
\newcommand{\Ewald}{\mathcal{W}}
\DeclareMathOperator{\diam}{diam}
\DeclareMathOperator{\dist}{dist}

\title[Universal optimality of renormalized jellium energies]{Universal optimality of renormalized jellium energies for completely monotone interactions}
\author{David Lee}
\address{School of Mathematical and Physical Sciences, University of Technology Sydney}
\email{davidchanwoo.lee@uts.edu.au}
\author{Alex Rose}
\address{Mathematical Sciences Institute, Australian National University}
\email{alex.rose@anu.edu.au}

\ifdefined\XeTeXversion
  \AddToHook{cmd/@setaddresses/before}{}
\fi

\begin{document}

\begin{abstract}
For the Riesz interaction $|x|^{-a}$ in dimensions $d=8$ and $24$,
we extend the result of Petrache and Serfaty on the thermodynamic
limit of jellium in cubes from $d-2\le a<d$ to $d-4<a<d$.
The minimum energy per particle converges to the periodic jellium
energy of $E_8$ and the Leech lattice, respectively.
Under explicit moment conditions on the mixing measure, we prove
the same result for positive Gaussian mixtures in both dimensions
and for $\Z$ in dimension $1$.
A sharp Fourier bound for the Gaussian pair energy gives a lower bound
with an explicit error from interactions across the boundary.
The error per particle vanishes on growing domains whose fixed-width
boundary layers have negligible relative volume.
In cubes we match the lower bound by constructing neutral cells of
zero dipole moment both in the interior and at the boundary.
\end{abstract}
\maketitle

\section{Introduction}

In a jellium model, particles with a specified pair interaction
are placed in a uniform neutralizing background. The same potential
governs the particle--particle, particle--background, and
background--background interactions, with the signs determined by
the charges \cite[Eq.~(50)]{Lew22}. The crystallization problem
concerns the minimum energy per particle at fixed density as the
region grows, and whether a lattice realizes that limit
\cite[Conjecture~35]{Lew22}; see also \cite[Eq.~(1.4)]{PS20}.
\par
The classical physical model is the Coulomb one-component plasma.
Its quantum counterpart is the neutralized electron gas studied
by Wigner \cite[after Eq.~(50)]{Lew22}. In the classical setting, Kunz
\cite{Kun74} studied the equilibrium states in one dimension,
and Lieb and Narnhofer \cite{LN75} established the thermodynamic
limit in three dimensions. The logarithmic Coulomb interaction
in two dimensions also governs the plasma description of certain
random matrix ensembles \cite{SS15}.
\par
In the planar Coulomb problem, Sandier and Serfaty \cite{SS15}
used a renormalized energy to describe the microscopic arrangement
of charges and identified the triangular lattice $A_2$ as the conjectured
minimizer. Petrache and Serfaty \cite{PS20} later showed how to
deduce crystallization from lattice universal optimality for
Coulomb and for the broader family of Riesz interactions $|x|^{-a}$,
which includes the Coulomb kernel at $a=d-2$ in $d\ge3$. Their
argument transfers a pair-energy comparison to periodic jellium
throughout the locally integrable Riesz range. With screening it
also identifies the thermodynamic minimum for
$\max(0,d-2)\le a<d$, with the logarithmic interpretation at $a=0$,
in dimensions where the required lattice optimality is known.
\par
A configuration is \emph{universally optimal} if it minimizes the
pair energy per particle, among configurations of the same density,
for every interaction $f(|x|^2)$ with $f$ completely monotone,
that is, $(-1)^k f^{(k)}(t)\ge0$ for every $k\ge0$ and $t>0$. The Cohn--Kumar conjecture \cite{CK07} predicts this
property for the triangular lattice, $E_8$, and the Leech lattice
in dimensions $2$, $8$, and $24$, respectively. By Bernstein's
theorem \cite[Thm.~1.4]{SSV12}, each potential in the class is a positive mixture of
Gaussians $G_s(x)=\e^{-s|x|^2}$, $s>0$, and a constant. Universal
optimality therefore reduces to minimizing the energy at every
Gaussian scale.
\par
The Euclidean energy bound of Cohn and Kumar grew out of the
Fourier linear programming bound for sphere packing of Cohn and
Elkies \cite{CE03,CK07}. In packing, the auxiliary function must
be nonpositive at every allowed pair distance. For a Gaussian
interaction, the auxiliary function $h_s$ must lie below $G_s$.
In both bounds the Fourier transform of the auxiliary function
is nonnegative. The pointwise comparison and Fourier positivity
give a lower bound on the Gaussian pair energy at fixed density,
so $h_s$ is a certificate for that bound. The certificate is sharp
if a lattice attains the bound, which proves its optimality for
$G_s$. Building on the sphere packing proofs in dimensions $8$
and $24$, Cohn, Kumar, Miller, Radchenko, and Viazovska
\cite{CKMRV22} constructed such certificates for every Gaussian
and proved universal optimality of $E_8$ and the Leech lattice. In dimension
one, Ventevogel and Nijboer \cite{VN79} proved optimality of $\Z$.
Cohn and Kumar \cite{CK07} gave a sharp certificate, and the bound of
Cohn and de Courcy-Ireland \cite[Prop.~2.2]{CD18} applies to general
configurations of fixed density.
\par
The Riesz kernels are themselves positive Gaussian mixtures.
Varying their mixing measure extends the jellium problem to
interactions with a screening length or with several length scales.
We study jellium for these Gaussian mixtures, allowing a constant
subtraction at small $s$ to include the logarithmic interaction
when the unrenormalized mixture diverges. For a long-range
interaction the pair energy may diverge even on a lattice. Jellium
instead measures the energy of the difference between the particles
and the neutralizing background.
\par
Onsager's lemma gives a lower bound on the Coulomb pair energy by
smearing the charges \cite{LN75,RS16}. In $d\ge3$, let $w(x)=|x|^{2-d}$
and let $\eta_i$ be a smooth, compactly supported radial probability
density centred at the point $a_i$. Newton's theorem gives
\[
\iint w(x-y)\eta_i(x)\eta_j(y)\dd x\dd y
\le w(a_i-a_j)\qquad(i\ne j).
\]
The smeared pair sum can then be bounded using positivity of the
Coulomb quadratic form, after subtracting the smeared self-energies.
Cohn and de Courcy-Ireland \cite[Prop.~2.2]{CD18} applied a
positive definite minorant to the particles minus a uniform
background to bound pair energy. We use a sharp Gaussian minorant
for the jellium energy itself.
Its Fourier positivity controls the quadratic term, and its
pointwise bound leaves an explicit interaction across the boundary.
A related Coulomb smearing estimate appears in \cite[Thm.~1]{GSI26}.
Our boundary term gives the lower bound along van Hove sequences,
that is, growing domains for which every boundary layer of fixed
width has volume $o(|\Omega|)$ (Theorem~\ref{thm:finite} and
Corollary~\ref{cor:lower}).
\par
Our main result is the cube thermodynamic limit
(Theorem~\ref{thm:limit} in Section~\ref{sec:limit}). A rectangular
sublattice lets us tile the interior with neutral cells of zero
dipole moment. For a cell of signed charge $\nu$, the dipole moment
is $\int x\dd\nu(x)$, which vanishes when the particles and the
background have the same barycentre. We preserve both cancellations
in a boundary layer of integer-volume pieces for any $R^d\in\N$.
For a lattice $\Ls$ satisfying \hyperref[hyp:U]{(U)} and \hyperref[hyp:O]{(O)},
the limiting minimum per particle, counting each pair once, is $\Jel_\sigma(\Ls)$ if
\[
\int_{(0,1)}s^{(4-d)/2}\sigma(\dd s)
+\int_{[1,\infty)}s^{-d/2}\sigma(\dd s)<\infty.
\]
For Riesz interactions in dimensions $8$ and $24$, this recovers
the jellium minimum of Petrache and Serfaty \cite{PS20} for
$d-2\le a<d$ and gives the cube limit also for $d-4<a<d-2$.
Their screening argument passes through the renormalized field
energy, whose minimum they also identify in their range. Here
the Gaussian certificate gives the lower bound directly in the
finite domain. For the upper bound, the two moment cancellations
in each cell make the interaction between cells start at fourth
order. The fourth Gaussian derivative supplies $s^2$, and summing
over cells costs $s^{-d/2}$ at small $s$. This gives the wider
Riesz range. Lauritsen \cite{Lau21} and Lewin \cite[Lemma~32]{Lew22} obtain the periodic
lattice value in that range along unions of dipole-free cells.
Our boundary construction gives the upper bound for general cubes.
In dimension one we also cover $0<a<1$, the logarithm, and
$-|x|^b$ for $0<b<2$, including the Coulomb case $b=1$ \cite{Kun74}.
\par
The planar conclusion holds under the sharp Gaussian certificate hypothesis
for the triangular lattice. OpenAI \cite[Thm.~1.2]{OAatomic} reports
such certificates. Its companion preprint \cite[Cor.~8.1]{OAplanar}
also treats the planar logarithmic and Riesz jellium minima.
Section~\ref{sec:periodic} gives a periodic Green-function representation.
Section~\ref{sec:infinite} treats infinite configurations observed through
expanding cubes.

\section{Completely monotone interactions}\label{sec:class}

\subsection{Conventions}
$\widehat f(\xi)=\int f(x)\e^{-2\pi i x\cdot\xi}\dd x$, so $\widehat{G_s}(\xi)=(\pi/s)^{d/2}\e^{-\pi^2|\xi|^2/s}$. For a lattice $\Ls\subset\R^d$, let $F_\Ls$ be a fundamental
cell, chosen so its lattice translates partition $\R^d$. Write
$|\Ls|=|F_\Ls|$ for the covolume and
$\Ls^*=\{\xi:\xi\cdot\lambda\in\Z\text{ for all }\lambda\in\Ls\}$ for the dual lattice.
If $X$ is $\Ls$-periodic, write $X\cap F_\Ls=\{x_1,\dots,x_N\}$.
Then $X=\Ls+\{x_1,\dots,x_N\}$ and its density is $\rho=N/|\Ls|$.

\subsection{The mixing measure}\label{sec:mixing}
Let $\sigma\neq0$ be a positive Radon measure on $(0,\infty)$. Where the integral exists, the interaction is
\begin{equation}\label{eq:gsigma}
g_\sigma(x)=\int_{(0,\infty)}\big(\e^{-s|x|^2}-\one_{(0,1)}(s)\big)\,\sigma(\dd s),
\end{equation}
which, when $\sigma((0,1))<\infty$, differs from $\int\e^{-s|x|^2}\sigma(\dd s)$ by the constant $\sigma((0,1))$. If $\int_{(0,1)}s\,\sigma(\dd s)<\infty$ and $\int_{[1,\infty)}\e^{-\eps s}\sigma(\dd s)<\infty$ for all $\eps>0$, then $g_\sigma(x)=f(|x|^2)$ with $-f'$ completely monotone, and by Bernstein's theorem applied to $-f'$ every such $f$ has the form $f(|x|^2)=g_\sigma(x)+C-c|x|^2$, $c\ge0$, allowing the zero mixing measure when $f$ is affine.

The table summarizes the conditions on $\sigma$. Proposition~\ref{prop:finite}
proves the periodic finiteness claims for (M) and (J).
\begin{center}
\begin{tabular}{@{}lll@{}}
\toprule
& condition & role\\
\midrule
(M) & $\int\e^{-\eps s-\eps/s}\sigma(\dd s)<\infty$ for every $\eps>0$ & Ewald energy\\
(J) & (M) and $\int_{[1,\infty)}s^{-d/2}\sigma(\dd s)<\infty$ & jellium energies\\
(R) & $\int_{(0,1)}s\,\sigma(\dd s)<\infty$ & small-$s$ convergence of $g_\sigma$\\
(Q) & (J) and $\int_{(0,1)}s^{(4-d)/2}\sigma(\dd s)<\infty$ & thermodynamic limit\\
(L) & (J) and $\int_{(0,1)}s^{(3-d)/2}\sigma(\dd s)<\infty$ & $O(R^{-1})$ upper error\\
\bottomrule
\end{tabular}
\end{center}
For (R), use $|\e^{-s|x|^2}-1|\le s|x|^2$ at small $s$,
with (M) controlling the large-$s$ tail off the origin.
Corollary~\ref{cor:lower} uses (J) for
the thermodynamic lower bound. The proof of Theorem~\ref{thm:limit}
uses (Q) to integrate the cell interaction estimate in
Lemma~\ref{lem:multipole}. Weighting the estimate by the separation
between cells gives (L) and a surface-order upper bound.
\par
Note (L)$\Rightarrow$(Q)$\Rightarrow$(J)$\Rightarrow$(M), (L)$\Rightarrow$(R), and (Q)$\Rightarrow$(R) for $d\ge2$. In $d=1$, (Q) can hold while (R) fails. In this case a neutral finite configuration with dipole $D\ne0$ has infinite energy in \eqref{eq:Esigma}: expanding $G_s$ at $s=0$ gives $E^s_\Omega+N=2s|D|^2+O(s^2)$. All examples below satisfy (R).

\begin{example}\label{ex:kernels}
\begin{enumerate}[leftmargin=2em]
\item Riesz, $|x|^{-a}$ with $a>0$: $\sigma(\dd s)=s^{a/2-1}\dd s/\Gamma(a/2)$; (J) iff $a<d$, (Q) iff $d-4<a<d$, (L) iff $d-3<a<d$; $g_\sigma=|x|^{-a}-2/(a\Gamma(a/2))$.
\item Logarithm: $\sigma(\dd s)=\dd s/(2s)$, $g_\sigma=-\log|x|-\gamma/2$; (J) always, (Q) iff $d\le 3$, (L) iff $d\le2$.
\item $-|x|^b$, $0<b<2$: $\sigma(\dd s)=c_b s^{-1-b/2}\dd s$, $c_b=(b/2)/\Gamma(1-b/2)$, $g_\sigma=-|x|^b+1/\Gamma(1-b/2)$; (J) always, (Q) iff $b<4-d$, (L) iff $b<3-d$.
\item Bernstein Green kernels: if $\psi$ is a nonconstant Bernstein function with potential measure $U_\psi$ and $d\ge3$, the Green function of $\psi(-\Delta)$ is $\int_0^\infty p_t\,U_\psi(\dd t)$ with $p_t$ the heat kernel \cite[Chs.~5 and~13]{SSV12}. With $s=1/(4t)$ this is \eqref{eq:gsigma} with $\sigma=(s/\pi)^{d/2}\iota_*(U_\psi|_{(0,\infty)})$, $\iota(t)=1/(4t)$, up to a constant. Condition (L) becomes $\int_{(1,\infty)}t^{-3/2}U_\psi(\dd t)<\infty$, which holds since $U_\psi([0,t])=\int_0^\infty\mathbb P(S_r\le t)\dd r\le\e\int_0^\infty\mathbb E\,\e^{-S_r/t}\dd r=\e/\psi(1/t)$ for the subordinator $S$ with Laplace exponent $\psi$, and $\psi(1/t)\ge\psi(1)/t$ for $t\ge1$ by concavity. An atom at zero contributes a contact term, omitted from the off-origin kernel. Local finiteness of the potential measure at zero and its linear growth at infinity give (J).
\item For a short-range mixture with $\int s^{-d/2}\sigma(\dd s)<\infty$,
all five conditions hold. Examples include $\e^{-|x|^2}$, $\e^{-|x|}$,
and $(|x|^2+\eps)^{-a/2}$ for $a>d$ and $\eps>0$. For the last
kernel, multiply the Riesz mixing measure by $\e^{-\eps s}$.
\end{enumerate}
\end{example}

\subsection{Sharp linear programming certificates}

A certificate $h_s$ bounds Gaussian pair energy from below
\cite[Prop.~9.3]{CK07}, sharply if a lattice attains the bound.
We use the same function for finite-volume jellium.

\begin{assumption}[U]\label{hyp:U}
$\Ls\subset\R^d$ is a lattice of covolume one such that for every $s>0$ there is a continuous $h_s\in L^1(\R^d)$ with $\widehat{h_s}\in L^1(\R^d)$ and
\[
h_s(x)\le G_s(x)\ (x\in\R^d),\qquad \widehat{h_s}\ge0,\qquad \widehat{h_s}(0)-h_s(0)=2\,p_s(\Ls),
\]
where $p_s(\Ls)=\tfrac12\sum_{\lambda\in\Ls\setminus0}\e^{-s|\lambda|^2}$ is the Gaussian pair energy per particle of the lattice.
\end{assumption}

\hyperref[hyp:U]{(U)} holds for $\Z$ by \cite[Prop.~9.6]{CK07} (there $\widehat{h_s}$ is continuous with compact support and $h_s$ decays like $|x|^{-2}$) and for $E_8$ and the Leech lattice by \cite[Lemma~6.2]{CKMRV22}; the inequality $h_s\le G_s$ at $x=0$ follows from $x\neq0$ by continuity. For the triangular lattice $A_2$, sharp Gaussian certificates
imply the universal optimality predicted by Cohn and Kumar \cite{CK07}.

We also use that $\Ls$ contains an orthogonal sublattice:

\begin{assumption}[O]\label{hyp:O}
After a rotation, $\Gamma=\bigoplus_{i=1}^d\ell_i\Z e_i\subset\Ls$ for some $\ell_i>0$.
\end{assumption}

This holds for $\Z$ ($\ell_i=1$), $E_8=D_8\cup(D_8+\tfrac12\mathbf 1)$ ($\ell_i=2$), the Leech lattice in its standard coordinates ($\ell_i=\sqrt8$, since $(8,0,\dots,0)/\sqrt8$ is a Leech vector) and $A_2$, generated by $\alpha(1,0)$ and
$\alpha(1/2,\sqrt3/2)$ with $\alpha=(2/\sqrt3)^{1/2}$ ($\ell_1=\alpha$, $\ell_2=\alpha\sqrt3$). Replacing $\Gamma$ by $k\Gamma$, $k\in\N$, we may take $\min_i\ell_i$ as large as we like.

\section{Periodic configurations}\label{sec:periodic}

\subsection{Gaussian energies}
Before integrating over the mixing measure we compare two energies
at a fixed scale $s$: the \emph{pair energy} $p_s$ and the
\emph{jellium energy} $e_s$, which includes the background. Write
$S(\xi)=\sum_{x\in X\cap F_\Ls}\e^{2\pi i\xi\cdot x}$ and
\begin{equation}\label{eq:pair}
p_s(X)=\frac1{2N}\sum_{x,y\in X\cap F_\Ls}\ \sideset{}{'}\sum_{\lambda\in\Ls}\e^{-s|x-y+\lambda|^2},\qquad
e_s(X)=p_s(X)-\frac\rho2\Big(\frac\pi s\Big)^{d/2}.
\end{equation}
The prime omits $x=y,\lambda=0$. Both energies depend only on $X$,
and $2p_s(X)$ is the lower $G_s$-energy per point of \cite{CKMRV22}.
\par
The normalization in $e_s$ comes from the uniform background of
density $\rho$. The particle--background interaction per particle is
$-\rho\int_{\R^d}G_s$, while the background--background interaction
contributes $\frac{\rho}{2}\int_{\R^d}G_s$ per particle, since there
is one unit of background charge per particle and each pair is counted
once. Rescaling $x$ by $\sqrt{s}$ gives
$\int_{\R^d}G_s(x)\dd x=(\pi/s)^{d/2}$. Thus the background subtracts
exactly the zero Fourier mode of the pair sum, as the following
formula shows.

\begin{lemma}\label{lem:poisson}
\[
e_s(X)=\frac{1}{2N|\Ls|}\Big(\frac\pi s\Big)^{d/2}\sum_{\xi\in\Ls^*\setminus0}\e^{-\pi^2|\xi|^2/s}|S(\xi)|^2-\frac12 .
\]
Consequently
\begin{enumerate}[label=\textup{(\roman*)}]
\item $e_s(X)\ge-\min\big(\tfrac12,\tfrac\rho2(\pi/s)^{d/2}\big)$;
\item $0\le e_s(X)+\tfrac12\le C_X s^{-d/2}\e^{-\pi^2|\xi_0|^2/s}$ for $s\le1$, with $\xi_0$ a shortest nonzero vector of $\Ls^*$;
\item $0\le p_s(X)\le C_X\e^{-s\delta^2/2}$ for $s\ge1$, with $\delta$ the minimal distance of $X$.
\end{enumerate}
\end{lemma}

\begin{proof}
Poisson summation gives
\[
\sum_\lambda\e^{-s|y+\lambda|^2}
=|\Ls|^{-1}(\pi/s)^{d/2}
\sum_{\xi\in\Ls^*}\e^{-\pi^2|\xi|^2/s}\e^{2\pi i\xi\cdot y}.
\] Summing over differences $x-y$ for $x,y\in X\cap F_\Ls$ and dividing by $2N$, the term $\xi=0$ is $\frac\rho2(\pi/s)^{d/2}$ and the omitted diagonal contributes $\frac12$. (i) follows from the formula and from $p_s\ge0$; (ii) and (iii) are read off the two series.
\end{proof}

\subsection{Renormalized energies}

Broad Gaussians are easy to sum in Fourier space, while narrow
Gaussians decay fast in physical space. Ewald \cite{Ewald21}
used this distinction to express electrostatic lattice potentials
as two rapidly convergent sums. Following Hardin, Saff, and Simanek
\cite{HSS}, we split the Gaussian mixture at $s=1$.

\begin{definition}\label{def:energies}
The \emph{Ewald energy} of a periodic configuration $X$ of density $\rho$ is
\begin{align*}
\Ewald_\sigma(X)&=\int_{(0,1)}\big(e_s(X)+\tfrac12\big)\sigma(\dd s)
+\int_{[1,\infty)}p_s(X)\,\sigma(\dd s).
\shortintertext{The \emph{jellium energy} includes the background at large $s$:}
\Jel_\sigma(X)&=\int_{(0,1)}\big(e_s(X)+\tfrac12\big)\sigma(\dd s)
+\int_{[1,\infty)}e_s(X)\,\sigma(\dd s).
\shortintertext{For $Y$ of the same density, the \emph{excess energy} of $X$ relative to $Y$ is}
\Delta_\sigma(X\,|\,Y)&=\int_{(0,\infty)}
\big(e_s(X)-e_s(Y)\big)\,\sigma(\dd s).
\end{align*}
The signed integrals are taken when at least one of their positive and negative parts is finite.
\end{definition}

We now justify the roles of (M) and (J) in the table in
Section~\ref{sec:mixing}.

\begin{proposition}\label{prop:finite}
Finiteness for every periodic $X$ is equivalent to \textup{(M)} for
$\Ewald_\sigma$ and to \textup{(J)} for $\Jel_\sigma$. At equal densities,
$\Delta_\sigma(X|Y)=\Ewald_\sigma(X)-\Ewald_\sigma(Y)$ under \textup{(M)}.
Under \textup{(J)} it also equals $\Jel_\sigma(X)-\Jel_\sigma(Y)$.
\end{proposition}

\begin{proof}
Lemma~\ref{lem:poisson}(ii),(iii) proves sufficiency for $\Ewald_\sigma$.
For $\Jel_\sigma$ the extra term is
$-\frac\rho2\int_{[1,\infty)}(\pi/s)^{d/2}\sigma(\dd s)$. For necessity, there are periodic configurations of density one with an arbitrarily short dual vector $\xi_0$ with $S(\xi_0)\neq0$ (take an $n$-fold supercell of $\Z^d$ and move one point), for which $e_s+\frac12\ge c_X s^{-d/2}\e^{-\pi^2|\xi_0|^2/s}$, and with two points at arbitrarily small distance $\delta$, for which $p_s\ge\frac1{2N}\e^{-s\delta^2}$. The small-$s$ test applies to both energies. For any fixed $X$,
$e_s(X)\sim-\frac\rho2(\pi/s)^{d/2}$ as $s\to\infty$ by (iii).
Thus finiteness of the jellium integral forces the large-$s$ moment
in (J), which also implies the large-$s$ part of (M).
\end{proof}

\subsection{The periodic Green function}

We combine the Gaussian scales into a single kernel that gives
the jellium energy from the particles in one cell.

\begin{theorem}\label{thm:repr}
Assume \textup{(J)} and recall that $X\cap F_\Ls$ contains the
$N$ particles in the fundamental cell. Put
\[
P_s(y)=\sum_{\lambda\in\Ls}\e^{-s|y+\lambda|^2}-|\Ls|^{-1}(\pi/s)^{d/2}.
\]
Then $G^\sigma_\Ls=\int P_s\,\sigma(\dd s)$ converges in $L^1(\R^d/\Ls)$ and pointwise on $\R^d\setminus\Ls$, its Fourier coefficients are
\[
\begin{aligned}
\widehat{G^\sigma_\Ls}(\xi)&=|\Ls|^{-1}\widehat g(\xi)
\quad (\xi\in\Ls^*\setminus0),\qquad \widehat{G^\sigma_\Ls}(0)=0,\\
\widehat g(\xi)&:=\int\Big(\frac\pi s\Big)^{d/2}
\e^{-\pi^2|\xi|^2/s}\sigma(\dd s),
\end{aligned}
\]
and
\[
\Jel_\sigma(X)=\frac1{2N}
\sideset{}{'}\sum_{x,y\in X\cap F_\Ls}
G^\sigma_\Ls(x-y)+\frac12R^\sigma_\Ls,\quad
R^\sigma_\Ls=\int\big(P_s(0)-\one_{[1,\infty)}(s)\big)\sigma(\dd s).
\]
Under \textup{(R)}, $R^\sigma_\Ls=\lim_{y\to0}\big(G^\sigma_\Ls(y)-g_\sigma(y)\big)$.
\end{theorem}

The prime omits the diagonal, which contributes the fixed term
$R^\sigma_\Ls/2$. Subtracting the cell average accounts for the background.

\begin{proof}
By definition, $e_s(X)=\frac1{2N}
\sum_{x,y\in X\cap F_\Ls,\,x\ne y}P_s(x-y)+\frac12(P_s(0)-1)$.
Adding $\frac12$ on $(0,1)$ and integrating gives the energy identity.
For $s<1$, $\|P_s\|_{L^\infty}\le C s^{-d/2}\e^{-\pi^2|\xi_0|^2/s}$ by Poisson summation, which is $\sigma$-integrable by (M). For $s\ge1$, $\|P_s\|_{L^1(\R^d/\Ls)}\le2(\pi/s)^{d/2}$, which is integrable by (J), and $\sum_\lambda\e^{-s|y+\lambda|^2}\le C_y\e^{-s\dist(y,\Ls)^2/2}$ for $y\notin\Ls$. The Fourier coefficients follow from Fubini. Finally $G^\sigma_\Ls(y)-g_\sigma(y)=\int\big(P_s(y)-\e^{-s|y|^2}+\one_{(0,1)}(s)\big)\sigma(\dd s)$, and dominated convergence as $y\to0$ (using $|1-\e^{-s|y|^2}|\le s|y|^2$ and (R) for $s<1$) gives the last claim.
\end{proof}

\begin{remark}
The nonzero Fourier coefficients identify the kernel as the mean-zero solution of
$\widehat g(D)^{-1}G=\delta_\Ls-|\Ls|^{-1}$. For
$\widehat g(\xi)=1/\psi(4\pi^2|\xi|^2)$ this is the Green function
of $\psi(-\Delta)$. If $U_\psi$ has an atom at zero, the off-origin
kernel of Example~\ref{ex:kernels} instead has multiplier
$1/\psi(4\pi^2|\xi|^2)-U_\psi(\{0\})$ at $\xi\ne0$.
The Riesz case recovers \cite[Lemma~1]{PS20}.
\end{remark}

\subsection{Periodic universal optimality}

\begin{theorem}\label{thm:periodic}
Under \hyperref[hyp:U]{(U)}, for any positive measure $\sigma\ne0$
and periodic configuration $X$ of density one,
$\Delta_\sigma(X|\Ls)\in[0,\infty]$. Thus $\Ls$ minimizes
$\Ewald_\sigma$ under (M), $\Jel_\sigma$ under (J), and the
pair energy $\int p_s\,\sigma(\dd s)$ from \eqref{eq:pair}
when finite. This includes $A_2$ under the same hypothesis.
For $E_8$ and the Leech lattice, zero excess forces $X\cong\Ls$.
\end{theorem}

\begin{proof}
At density one the linear programming bound
\cite[Prop.~9.3]{CK07} gives
$2p_s(X)\ge\widehat h_s(0)-h_s(0)=2p_s(\Ls)$ by \hyperref[hyp:U]{(U)}. At equal densities this is also the
comparison for $e_s$, so integration gives the energy inequalities.
If $\Delta_\sigma=0$, equality holds for $\sigma$-almost every $s$.
For $E_8$ and the Leech lattice, equality at one scale gives
$X\cong\Ls$ by \cite[Theorem~1.4]{CKMRV22}.
\end{proof}

\section{The finite-volume inequality}\label{sec:finite}

We use $\mathcal E^\sigma_\Omega$ for the total jellium energy in
$\Omega$, counting ordered pairs. Thus $\mathcal E^\sigma_\Omega/(2N)$
is the finite-volume counterpart of the periodic jellium energy per particle
$\Jel_\sigma$ in Definition~\ref{def:energies}.

Let $\Omega\subset\R^d$ be bounded and measurable, of volume $N\in\N$.
For $N$ particles at $a_1,\ldots,a_N\in\R^d$, write $m=\sum_i\delta_{a_i}$
and $\mu=\one_\Omega\dd x$. At scale $s>0$ the energy is
\[
E^s_\Omega(a)=\sum_{i\ne j}G_s(a_i-a_j)-2\sum_i\int_\Omega G_s(a_i-y)\dd y+\iint_{\Omega^2}G_s(x-y)\dd x\dd y,
\]
and, under \textup{(J)}, set
\begin{equation}\label{eq:Esigma}
\mathcal E^\sigma_\Omega(a)=\int_{(0,\infty)}\big(E^s_\Omega(a)+N\one_{(0,1)}(s)\big)\,\sigma(\dd s)\in(-\infty,\infty].
\end{equation}
The integral is well defined because $E^s_\Omega+N=\iint G_s\dd(m-\mu)^{\otimes2}\ge0$ (diagonal included) for $s<1$, and is bounded below for $s\ge1$ by $-2\sum_i\int_\Omega G_s(a_i-\cdot)\ge-2N(\pi/s)^{d/2}$. Under \textup{(R)} and \textup{(J)}, $\mathcal E^\sigma_\Omega$ is the jellium energy $\sum_{i\neq j}g_\sigma(a_i-a_j)-2\sum_i\int_\Omega g_\sigma(a_i-y)\dd y+\iint_{\Omega^2}g_\sigma$, since the constant $-\one_{(0,1)}(s)$ in \eqref{eq:gsigma} contributes $-(N(N-1)-2N^2+N^2)=N$. If $g_\sigma=g+\kappa$, the energy for $g$ is $\mathcal E^\sigma_\Omega+N\kappa$. Thus the minimum for the unshifted Riesz interaction on cubes has limit $2\Jel_\sigma(\Ls)-2/(a\Gamma(a/2))$ per particle in the range of Theorem~\ref{thm:limit}. For a background of density $\rho$, $E^s_{\Omega,\rho}$ and $\mathcal E^\sigma_{\Omega,\rho}$ are defined with $\mu=\rho\one_\Omega$ and $|\Omega|=N/\rho$.

\begin{theorem}\label{thm:finite}
Assume \hyperref[hyp:U]{(U)}. For every $s>0$, $\Omega$ and $a$ as above,
\[
E^s_\Omega(a)\ge 2N e_s(\Ls)-B_s(\Omega),\qquad
B_s(\Omega)=\int_\Omega\int_{\Omega^c}\varphi_s(x-y)\dd y\dd x,
\]
where $\varphi_s=G_s-h_s\ge0$. Integrability of $G_s$ and $h_s$ gives
$\varphi_s\in L^1$ even when the minorant takes negative values. In particular
$0\le B_s(\Omega)\le N\int\varphi_s\le -2Ne_s(\Ls)$.
The integral involves precisely the background pairs with one endpoint
inside $\Omega$ and the other outside.
Define $b_s(\Omega)=\sup_a (2Ne_s(\Ls)-E^s_\Omega(a))_+$.
Then $b_s$ is measurable and
$b_s(\Omega)\le\min\{B_s(\Omega),2N(e_s(\Ls)+\tfrac12)\}$.
Under (J),
\[
\mathcal E^\sigma_\Omega(a)\ge 2N\Jel_\sigma(\Ls)
-\int b_s(\Omega)\,\sigma(\dd s).
\]
More generally, for a background of density $\rho$ and $|\Omega|=N/\rho$,
\begin{equation}\label{eq:rho}
\begin{aligned}
E^s_{\Omega,\rho}(a)&\ge 2Ne_s(\Ls)-N(\rho-1)\int\varphi_s-\rho^2B_s(\Omega),\\
0&\le\int\varphi_s\le-2e_s(\Ls)\le\min\big(1,(\pi/s)^{d/2}\big).
\end{aligned}
\end{equation}
\end{theorem}

\begin{proof}
Split $G_s=h+\varphi$ with $h=h_s$. Write $\nu=m-\mu$ and let
$\iint'$ denote integration against $\nu^{\otimes2}$ omitting the $N$
particle self-interactions. Then $E^s_\Omega=\iint'G_s$.
\par
\emph{The $h$-part.} Fourier inversion gives
\[
\iint'h+Nh(0)=\iint h(x-y)\dd\nu(x)\dd\nu(y)
=\int\widehat h(\xi)|\widehat\nu(\xi)|^2\dd\xi\ge0.
\]
\par
\emph{The $\varphi$-part.} Since $\varphi\ge0$, $\sum_{i\neq j}\varphi(a_i-a_j)\ge0$ and $\int_\Omega\varphi(a_i-y)\dd y\le\int\varphi$, while $\iint_{\Omega^2}\varphi=|\Omega|\int\varphi-B_s$. Hence $\iint'\varphi\ge-N\int\varphi-B_s$.
\par
\emph{Adding,} the sharp identity gives $h(0)+\int\varphi
=(\pi/s)^{d/2}-2p_s(\Ls)=-2e_s(\Ls)$, hence
$E^s_\Omega\ge 2Ne_s(\Ls)-B_s$.
\par
Fourier inversion gives $h(0)=\int\widehat h\ge0$. The sharp identity thus
bounds $\int\varphi$ by $-2e_s(\Ls)$, and Lemma~\ref{lem:poisson}(i)
bounds the latter by $\min(1,(\pi/s)^{d/2})$.
\par
The supremum defining $b_s$ is lower semicontinuous in $s$
because $E^s_\Omega(a)$ and $e_s(\Ls)$ are continuous for fixed $a$.
Positive definiteness gives $E^s_\Omega(a)+N\ge0$ and hence the
second bound on $b_s$. The small-$s$ estimate from
Lemma~\ref{lem:poisson} and the large-$s$ bound on $B_s$ give
integrability under (J).
\par
\emph{Density $\rho$.} With $\mu=\rho\one_\Omega$ the $h$-part is still $\ge-Nh(0)$, and the $\varphi$-part is $\ge-2\rho N\int\varphi+\rho^2(|\Omega|\int\varphi-B_s)=-\rho N\int\varphi-\rho^2B_s$. Adding and using $h(0)+\int\varphi=-2e_s$ gives \eqref{eq:rho}.
\end{proof}

\begin{corollary}\label{cor:lower}
Assume \hyperref[hyp:U]{(U)} and \textup{(J)}. Let $\Omega_n$ be bounded with $|\Omega_n|=N_n/\rho_n$, $N_n\to\infty$, $\rho_n\to1$, and $|\{x:\dist(x,\partial\Omega_n)<r\}|=o(N_n)$ for each $r>0$. Then
\[
\liminf_{n\to\infty}\frac1{N_n}\inf_{a\in(\R^d)^{N_n}}\mathcal E^\sigma_{\Omega_n,\rho_n}(a)\ \ge\ 2\Jel_\sigma(\Ls).
\]
\end{corollary}

\begin{proof}
Write $E_n^s=E^s_{\Omega_n,\rho_n}(a^{(n)})$ for any sequence of configurations
and $r_n(s)=(2e_s(\Ls)-E_n^s/N_n)_+$. By \eqref{eq:rho},
\[
r_n(s)\le |\rho_n-1|\int\varphi_s+\rho_n^2 B_s(\Omega_n)/N_n.
\]
For fixed $s$, write $B_s(\Omega_n)=\int\varphi_s(z)|\Omega_n\setminus(\Omega_n+z)|\dd z$.
The set in the integrand lies within $|z|$ of the boundary.
Its volume divided by $N_n$ tends to zero for each $z$ and is bounded by
$1/\rho_n$. Since $\varphi_s\in L^1$, dominated convergence gives $r_n(s)\to0$.
\par
To integrate in $s$, positivity gives $r_n(s)\le 2e_s(\Ls)+1$ for $s<1$.
For $s\ge1$, use $B_s\le|\Omega_n|\int\varphi_s$ and \eqref{eq:rho}
to obtain $r_n(s)\le 3(\pi/s)^{d/2}$ for large $n$.
The first bound is integrable by Lemma~\ref{lem:poisson}(ii) and (M),
and the second by (J). Each $r_n$ is continuous, so
$\int r_n\dd\sigma\to0$ by dominated convergence. Hence
$\mathcal E^\sigma_{\Omega_n,\rho_n}(a^{(n)})/N_n\ge
2\Jel_\sigma(\Ls)-\int r_n\dd\sigma$ for every choice of configurations.
\end{proof}

\section{The thermodynamic limit}\label{sec:limit}

For the upper bound in $K_R=[0,R)^d$, with $N=R^d\in\N$, we
tile the interior by neutral lattice cells of zero dipole moment
and preserve these cancellations at the boundary. This controls
long-range interactions in the trial configuration, the role
usually played by screening. Lemma~\ref{lem:multipole} uses the
cancellation in both cells to reach fourth order in the Gaussian
Taylor expansion, giving the decay needed below the Riesz screening
range. Lemma~\ref{lem:dipole} then supplies the lattice cells.

\subsection{Multipole estimates}

For finite signed measures $\mu,\mu'$ put
\[
I_s(\mu,\mu')=\iint G_s(x-y)\dd\mu(x)\dd\mu'(y).
\]
A \emph{charge} is a measure $\mu=\sum_{x\in A}\delta_x-\one_P\dd x$ with $A$ finite, $P$ bounded measurable, $\#A=|P|$, and $\int x\dd\mu=0$ (zero mass and zero dipole). We fix constants $D,T,c_0,\delta_*>0$ and consider families of charges $\mu_\alpha=\sum_{A_\alpha}\delta_x-\one_{P_\alpha}$ such that: $\diam(A_\alpha\cup P_\alpha)\le D$; $\#A_\alpha\le T$; the $P_\alpha$ are pairwise disjoint and each contains a ball of radius $c_0$; the $A_\alpha$ are pairwise disjoint; and distinct points of $\bigcup_\alpha A_\alpha$ are at distance $\ge\delta_*$. Write $z_\alpha$ for a point of $P_\alpha$.

\begin{lemma}[Dipole-free cell estimates]\label{lem:multipole}
Put $r_{\alpha\beta}=|z_\alpha-z_\beta|$ and
$I_{\alpha\beta}=I_s(\mu_\alpha,\mu_\beta)$. There is a constant
$C=C(d,D,T,c_0,\delta_*)$ with the following properties.
\begin{enumerate}[label=\textup{(\alph*)}]
\item For $s\le1$, each pair satisfies
$|I_{\alpha\beta}|\le Cs^2\e^{-s(r_{\alpha\beta}-2D)_+^2/2}$.
\item For $s\le1$ and each $\alpha$,
\[
\sum_\beta |I_{\alpha\beta}|\le Cs^{(4-d)/2},\qquad
\sum_\beta r_{\alpha\beta}|I_{\alpha\beta}|\le Cs^{(3-d)/2}.
\]
\item For $s\ge1$ and each $\alpha$,
\[
\big|I_{\alpha\alpha}-\#A_\alpha\big|
+\sum_{\beta\ne\alpha}(1+r_{\alpha\beta})|I_{\alpha\beta}|
\le C(\e^{-s\delta_*^2/2}+s^{-d/2}).
\]
\end{enumerate}
\end{lemma}

\begin{proof}
(a) The measure $\rho=\mu_\alpha*\widetilde{\mu_\beta}$ (image of $\mu_\alpha\otimes\mu_\beta$ under $(x,y)\mapsto x-y$) has total variation $\le(2T)^2$, support in $B(w_0,2D)$ with $w_0=z_\alpha-z_\beta$, and vanishing moments of order $\le3$: $\int(x-y)^\gamma\dd\mu_\alpha\dd\mu_\beta$ expands into terms $\int x^{\beta_1}\dd\mu_\alpha\int y^{\beta_2}\dd\mu_\beta$ with $|\beta_1|+|\beta_2|\le3$, so $|\beta_1|\le1$ or $|\beta_2|\le1$. Hence $I_s=\int(G_s-T_3)\dd\rho$ with $T_3$ the Taylor polynomial of $G_s$ of order $3$ at $w_0$, and $|G_s-T_3|(w)\le\frac{|w-w_0|^4}{24}\sup_{[w_0,w]}|\nabla^4G_s|$. Since $|\nabla^4G_s(z)|\le Cs^2(1+s|z|^2)^2\e^{-s|z|^2}\le C's^2\e^{-s|z|^2/2}$ and $|z|\ge(|w_0|-2D)_+$ on the segment, (a) follows.

(b) The $P_\beta$ are disjoint and contain balls of radius $c_0$, so $\#\{\beta:|z_\alpha-z_\beta|\le r\}\le C(1+r)^d$. Summing (a), $\sum_\beta s^2\e^{-s(|z_\alpha-z_\beta|-2D)_+^2/2}(1+|z_\alpha-z_\beta|)^k\le Cs^2\big(1+s^{-(d+k)/2}\big)$ for $k=0,1$ and $s\le1$.

(c) Write $H_s(w)=(1+|w|+2D)G_s(w)$. For a pair of
points $x,y$ in the supports of charges $\alpha,\beta$, this
absorbs the weight $1+|z_\alpha-z_\beta|$. After expanding the
charges, the off-diagonal point--point sum is bounded by
$C\e^{-s\delta_*^2/2}$ by separation. The terms in which the
second charge contributes its background are bounded by
$(\#A_\alpha+|P_\alpha|)\int H_s$, using disjointness of the
$P_\beta$. For the remaining point--background term, integrate
$H_s(x-y)$ over $x\in P_\alpha$ and sum over the points $y$
of the family. Only a bounded number of points lie within distance one of $P_\alpha$,
and each contributes at most $\int H_s=O(s^{-d/2})$. For all remaining
points, packing and Gaussian decay bound the sum uniformly on $P_\alpha$
by $O(\e^{-s/2})$. In the self term
the diagonal contributes exactly $\#A_\alpha$, and the remaining
terms obey these bounds.
\end{proof}

\subsection{Choosing the lattice cells}

For the interior tiling, we choose one dipole-free cell for
Lemma~\ref{lem:multipole} and translate it by $\Gamma$.

\begin{lemma}\label{lem:dipole}
Let $\Ls$ be a lattice of covolume one containing $\Gamma=\bigoplus\ell_i\Z e_i$. There is $c\in\R^d$ such that, with $C_k=c+\sum_ik_i\ell_ie_i+\prod_i[0,\ell_i)$, no point of $\Ls$ lies on $\partial C_k$ and $\sum_{x\in\Ls\cap C_k}x=\int_{C_k}x\dd x$ for every $k\in\Z^d$.
\end{lemma}

\begin{proof}
The points in $C_0$ represent the finite group $\Ls/\Gamma$, one
per coset. In coordinate $i$ their residues modulo $\ell_i$ form a
finite subgroup of $\R/\ell_i\Z$, each residue occurring with the
same multiplicity. If the subgroup has order $q_i$, its residues are
$0,t_i,\ldots,(q_i-1)t_i$ with $t_i=\ell_i/q_i$. Take $c_i=-t_i/2$.
The two faces now lie halfway between consecutive coordinate levels,
and the mean coordinate of the points is $(q_i-1)t_i/2=c_i+\ell_i/2$,
the midpoint of the interval. This choice works in every coordinate
at once. Each cell contains $[\Ls:\Gamma]=|C_0|$ points, so equality
of barycentres gives zero dipole. Translation by $\Gamma$ gives all cells.
\end{proof}

\subsection{The shell}

The rectangular lattice cells fill a block $B$ inside the cube.
The remaining region $S=K_R\setminus B$ is the shell. Even though
it occupies a vanishing fraction of the cube, its charges interact
with the entire interior. To retain the cancellations of
Lemma~\ref{lem:multipole}, we partition the shell into bounded pieces
of integer volume, each with room to place particles symmetrically
about its barycentre. The integer volume allows exact neutrality,
and the symmetric placement makes the dipole moment vanish.

\begin{lemma}\label{lem:shell}
Let $\Gamma$ be as in \hyperref[hyp:O]{(O)}, with integer covolume $|\Gamma|$ and $\ell_{\min}=\min\ell_i$ large enough, depending only on $d$ and $\ell_{\max}/\ell_{\min}$. For $R\ge4\ell_{\max}$ with $R^d\in\N$ put $m_i=\lfloor R/\ell_i\rfloor-1$, $B=\prod_i[0,m_i\ell_i)$ and $S=K_R\setminus B$. Then $S$ is partitioned into measurable sets $P_1,\dots,P_q$, $q\le C R^{d-1}$, such that $|P_j|\in\N$, $\diam P_j\le 5\sqrt d\,\ell_{\max}$, and $P_j\supset B(b_j,\ell_{\min}/4)$ where $b_j$ is the barycentre of $P_j$.
\end{lemma}

\begin{proof}
For each $i$ split $[0,R)$ into $[k\ell_i,(k+1)\ell_i)$, $0\le k<m_i$, and $O_i=[m_i\ell_i,R)$, of length in $[\ell_i,2\ell_i)$. Products of these intervals partition $K_R$ into boxes with sides in $[\ell_{\min},2\ell_{\max})$; $B$ is the union of those with no factor $O_i$, and the remaining \emph{shell boxes} $Q$ number at most $CR^{d-1}$. Two shell boxes are adjacent if they share a facet; the adjacency graph is connected (for $d=1$ there is one shell box). Fix a spanning tree with a root. Process boxes from the leaves up. A non-root box $Q$ with children $Q'_1,\dots$ receives slabs $T_{Q'_i}\subset Q'_i$ (defined inductively) and has \emph{load} $V_Q=|Q|+\sum_i|T_{Q'_i}|$; let $T_Q\subset Q$ be the slab adjacent to the facet shared with the parent, of volume $V_Q-\lfloor V_Q\rfloor\in[0,1)$ and thickness $\tau_Q\le\ell_{\min}^{1-d}$. Put $P_Q=(Q\setminus T_Q)\cup\bigcup_iT_{Q'_i}$, and for the root $P_Q=Q\cup\bigcup_iT_{Q'_i}$. Then $|P_Q|=\lfloor V_Q\rfloor\in\N$ for non-root boxes, and $|P_{\rm root}|\in\N$ because $|S|=R^d-\big(\prod_im_i\big)|\Gamma|\in\N$ by the integer covolume hypothesis. Each box contains only its own slab $T_Q$ (the slabs of its children lie in the children), and $\tau_Q\le\ell_{\min}^{1-d}\le\ell_{\min}/8$ once $\ell_{\min}^d\ge8$ (in $d=1$, $\ell_{\min}\ge8$).

$P_Q$ lies within distance $\ell_{\min}^{1-d}$ of $Q$ and contains $Q$ minus its $\ell_{\min}^{1-d}$-collar, hence the ball of radius $\frac38\ell_{\min}$ about the centre $z_Q$ of $Q$. Its barycentre satisfies $|P_Q||b_Q-z_Q|\le(2d+1)\cdot 5\sqrt d\,\ell_{\max}$, since $P_Q$ differs from $Q$ by at most $2d+1$ sets of volume $<1$ within distance $5\sqrt d\,\ell_{\max}$ of $z_Q$; as $|P_Q|\ge\ell_{\min}^d-1$, $|b_Q-z_Q|\le\ell_{\min}/8$ for $\ell_{\min}$ large. Hence $B(b_Q,\ell_{\min}/4)\subset P_Q$.
\end{proof}

Under \hyperref[hyp:U]{(U)} and \hyperref[hyp:O]{(O)}, $|\Gamma|=[\Ls:\Gamma]\in\N$.
Passing to $k\Gamma$, $k\in\N$, makes $\ell_{\min}$ as large as needed.

\subsection{The cube limit}

\begin{theorem}\label{thm:limit}
Assume \hyperref[hyp:U]{(U)}, \hyperref[hyp:O]{(O)}, and \textup{(Q)}. Then
\[
\lim_{R\to\infty,\ R^d\in\N}\ \frac1{R^d}\inf_{a\in K_R^{N}}\mathcal E^\sigma_{K_R}(a)=2\Jel_\sigma(\Ls).
\]
Under \textup{(L)}, for all sufficiently large $R$ with $R^d\in\N$,
$\inf_{a\in K_R^N}\mathcal E^\sigma_{K_R}(a)\le2N\Jel_\sigma(\Ls)+CR^{d-1}$.
\end{theorem}

\begin{proof}
The lower bound is Corollary~\ref{cor:lower} with $\rho_n=1$. For the upper bound fix $\Gamma$ as in Lemma~\ref{lem:shell}, translate $\Ls$ so that the zero-dipole cells of Lemma~\ref{lem:dipole} are $C_k=\sum k_i\ell_ie_i+\prod[0,\ell_i)$, and let $B,S,P_j$ be as in Lemma~\ref{lem:shell}. The configuration $a$ consists of the points of $\Ls$ in $B$ (that is, in the cells $C_k\subset B$) and, in each $P_j$, $n_j=|P_j|$ points in $B(b_j,\ell_{\min}/8)$, placed symmetrically about $b_j$ (with $b_j$ itself if $n_j$ is odd) at mutual distance $\ge\delta_1>0$, where $\delta_1$ depends only on $\ell_{\min}$ and $\max_jn_j\le(2\ell_{\max})^d+2d+1$. Then each $\mu_j=\sum\delta_x-\one_{P_j}$ has zero mass and dipole, and so has each cell charge $\nu_k$. The family $\{\nu_k\}\cup\{\mu_j\}$ satisfies the assumptions of Lemma~\ref{lem:multipole} with $\delta_*=\min(\delta_\Ls,\delta_1,\ell_{\min}/8)$, $\delta_\Ls$ the minimal distance of $\Ls$, since shell points are at distance $\ge\ell_{\min}/8$ from $\partial P_j$ and no lattice point lies on a cell boundary.

Let $\nu=\sum_k\nu_k+\sum_j\mu_j$, $N_B=\#(\Ls\cap B)$ and $N=N_B+\sum_jn_j=R^d$. Since $\mathcal E^\sigma_{K_R}(a)-2N\Jel_\sigma(\Ls)=\int\big(E^s_{K_R}-2Ne_s(\Ls)\big)\sigma(\dd s)$ and $E^s_{K_R}+N=I_s(\nu,\nu)$,
\begin{multline}\label{eq:decomp}
E^s_{K_R}-2Ne_s(\Ls)=\Big[\sum_{k,k'}I_s(\nu_k,\nu_{k'})-2N_B\big(e_s+\tfrac12\big)\Big]+2\sum_{k,j}I_s(\nu_k,\mu_j)\\
+\sum_{j\ne j'}I_s(\mu_j,\mu_{j'})+\sum_j\Big[I_s(\mu_j,\mu_j)-2n_j\big(e_s+\tfrac12\big)\Big],
\end{multline}
with $e_s=e_s(\Ls)$.
\par
\emph{Bulk.} The cell charges are translates by $\Gamma$; put $I_s(v)=I_s(\nu_0,\tau_v\nu_0)$ and $n(v)=\prod_i(m_i-|v_i|/\ell_i)_+$ for $v\in\Gamma$, so $\sum_{k,k'}I_s(\nu_k,\nu_{k'})=\sum_vn(v)I_s(v)$. By Poisson summation over $\Gamma$, and because $\widehat{\one_{C_0}}$ vanishes on $\Gamma^*\setminus0$,
\[
\sum_{v\in\Gamma}I_s(v)=\frac1{|\Gamma|}\Big(\frac\pi s\Big)^{d/2}\sum_{\xi\in\Gamma^*\setminus0}\e^{-\pi^2|\xi|^2/s}|S(\xi)|^2=2N_c\big(e_s+\tfrac12\big),
\]
with $N_c=|\Gamma|$ the number of points per cell (Lemma~\ref{lem:poisson} for $X=\Ls$ viewed as $\Gamma$-periodic). With $M=\prod m_i$, $N_B=MN_c$, so the first bracket in \eqref{eq:decomp} equals $-\sum_v(M-n(v))I_s(v)$, and $0\le M-n(v)\le M\min(1,C|v|/R)$.
\par
\emph{Estimates.} By Lemma~\ref{lem:multipole}, with $q\le CR^{d-1}$ shell pieces and $M\le CR^d$ cells,
\[
\frac1N\Big|E^s_{K_R}-2Ne_s\Big|\le\epsilon_R(s):=C\sum_{v\in\Gamma}\min\Big(1,\frac{|v|}R\Big)|I_s(v)|+\frac CR\,\Phi(s),
\]
where $\Phi(s)=s^{(4-d)/2}+s^2$ for $s<1$ and $\Phi(s)=\e^{-s\delta_*^2/2}+s^{-d/2}$ for $s\ge1$. Here the cross, shell--shell and shell self terms use Lemma~\ref{lem:multipole}(b),(c) (for the self terms with $s<1$ we use (a) with $\alpha=\beta$ and $2n_j(e_s+\frac12)\le Cs^{-d/2}\e^{-c/s}\le Cs^2$; for $s\ge1$, $|e_s|\le C(\e^{-cs}+s^{-d/2})$). For each $s$, $\epsilon_R(s)\to0$ as $R\to\infty$ by dominated convergence in $v$, and
\[
\epsilon_R(s)\le C\Phi(s)\quad\text{and}\quad\epsilon_R(s)\le\frac CR\big(\Phi(s)+s^{(3-d)/2}\one_{(0,1)}(s)\big)
\]
by Lemma~\ref{lem:multipole}(b),(c). Under (Q), $\Phi$ is $\sigma$-integrable ($s^2\le s^{(4-d)/2}$ on $(0,1)$ for $d\ge0$; at infinity (M) and (J)), so $N^{-1}|\mathcal E^\sigma_{K_R}(a)-2N\Jel_\sigma(\Ls)|\le\int\epsilon_R\dd\sigma\to0$; under (L) it is $O(R^{-1})$.
\end{proof}

\section{Infinite configurations}\label{sec:infinite}

For a locally finite $X\subset\R^d$ let $n_R=\#(X\cap K_R)$, $\rho_R=n_R/R^d$, and say $X$ has density one in these windows if $\rho_R\to1$. Define
\[
\begin{aligned}
\mathbb E_\sigma(X)&=\liminf_{R\to\infty}\frac1{R^d}
\mathcal E^\sigma_{K_R,\rho_R}(X\cap K_R),\\
e^-_s(X)&=\liminf_{R\to\infty}\frac1{2R^d}
E^s_{K_R,\rho_R}(X\cap K_R).
\end{aligned}
\]

\begin{theorem}\label{thm:infinite}
Assume \hyperref[hyp:U]{(U)} and let $X$ have density one in the windows $K_R$.
\begin{enumerate}[label=\textup{(\alph*)}]
\item Under \textup{(J)}, $\mathbb E_\sigma(X)\ge2\Jel_\sigma(\Ls)$.
Under \textup{(Q)}, if \hyperref[hyp:O]{(O)} holds with $\ell_i=\ell$ for all $i$,
aligning $\Gamma$ with the cube axes and translating $\Ls$ as in
Lemma~\ref{lem:dipole} gives a minimizer. This applies
to $\Z$, $E_8$, and the Leech lattice.
\item For every positive $\sigma$, $\Delta_\sigma(X):=\int\big(e^-_s(X)-e_s(\Ls)\big)\sigma(\dd s)\in[0,\infty]$. Every translate of $\Ls$ has zero scale-wise excess.
\end{enumerate}
\end{theorem}

\begin{proof}
(a) Apply Corollary~\ref{cor:lower} along any sequence $R\to\infty$,
using $n_R/R^d\to1$. For the aligned translate and $R\in\ell\N$, the
cube consists of whole dipole-free cells. The bulk estimate in the proof
of Theorem~\ref{thm:limit} therefore gives convergence to $2\Jel_\sigma(\Ls)$
along this subsequence, which suffices for equality in the lower limit.
For $A_2$, under \hyperref[hyp:U]{(U)} and \textup{(Q)}, the energy per unit
volume of the aligned translate converges to $2\Jel_\sigma(A_2)$ in the
rectangles $\prod_i[0,m\ell_i)$ as $m\to\infty$ through integers.
\par
(b) The normalized window energy is left-continuous in $R$ for fixed $s$:
by local finiteness the half-open cubes contain the same points for all
radii sufficiently close to $R$ from below, and the background integrals converge.
Thus the lower limit can be taken over rational $R$. Each fixed-window energy
is continuous in $s$, so $e_s^-(X)$ is Borel measurable. For fixed $s$, the boundary estimate in the proof of
Corollary~\ref{cor:lower} and \eqref{eq:rho} give $e_s^-(X)\ge e_s(\Ls)$.
\par Fix $s$ and
$X=\Ls+t$. In the particle sum per point, truncation to $|x-y|\le r$
costs at most $\sum_{v\in\Ls,\,|v|>r}G_s(v)$. Only the
$O_r(R^{d-1})$ lattice points within $r$ of the boundary lose any
of the remaining neighbours. Thus the ordered pair sum per point
tends to $2p_s(\Ls)$. The same boundary-layer argument for the
particle--background and background--background terms uses the tail
$\int_{|z|>r}G_s(z)\dd z$. Since $\rho_R\to1$, their combined contribution
per point tends to $-\int G_s$. This gives $e^-_s(X)=e_s(\Ls)$.
\end{proof}

\section{Further questions: local order and boundary effects}

The cube limit determines the minimum energy per particle. A finer problem
is to describe the neighbours of a typical particle when the total energy
is within $o(N)$ of the minimum. For $E_8$ and the Leech lattice, fix a
radius between two successive lattice shells and a tolerance $\eps>0$.
One would like to show that, around all but $o(N)$ particles, the neighbours
within that radius can be matched to the corresponding lattice points
within $\eps$, up to a Euclidean isometry fixing the particle. At each Gaussian scale
the proof of Theorem~\ref{thm:finite} discards the nonnegative pair sum
of $G_s-h_s$. Retaining it could bound the number of nearby pairs whose
separations stay away from the radii at which $h_s=G_s$. The difficulty is to
recover a whole neighbourhood from those distances. The sphere-packing
stability estimates of \cite{BRR24} give a geometric precedent. For complete
Bernstein symbols, the extension of \cite{KM18} may also give local control
through a field energy as in \cite{PS20}.
\par
Growing balls of integer volume are a first test of the cube limit on
other domains. Corollary~\ref{cor:lower} already gives the lower bound.
For the upper bound one needs to fill the gap between the lattice cells and
the curved boundary with uniformly bounded, neutral, dipole-free cells
whose particles remain uniformly separated. Related boundary constructions
appear in \cite{LLS19,Lau21}. A different issue arises for longer-range
interactions. In a cell with one particle at its barycentre, the particle
has zero second moment about that point, while the background has positive
second moment. This suggests looking for cells containing several lattice
points whose second moments match those of the background. If the same
matching could be achieved at the boundary, the Taylor expansion in
Lemma~\ref{lem:multipole} would start at order six, suggesting the Riesz
range $d-6<a<d$ in dimensions $8$ and $24$.

\par\medskip\noindent\textbf{Use of AI tools.}
During the preparation of this article, the authors used Claude
Opus 5.5 (Anthropic) and GPT-6.2 Astra (OpenAI, accessed through
ChatGPT) to assist with drafting and revising the text,
restructuring and writing out proofs, performing symbolic and
numerical checks, and checking bibliographic details and citations
against the sources.
All AI-assisted material was reviewed and edited by the authors,
who take full responsibility for the content of the article.
\par

\end{document}